\documentclass[aps,pra,twocolumn,superscriptaddress,nofootinbib]{revtex4-2}
\usepackage{amsmath,amssymb,bm,graphicx,xcolor}
\usepackage[colorlinks=true,allcolors=blue]{hyperref}
\newcommand{\ev}[1]{\langle #1\rangle}
\newcommand{\Lam}{\hat{\Lambda}}
\newcommand{\eps}{\hat{\bm\epsilon}}
\begin{document}

\title{Ring currents and the Jahn--Teller effect in the benzene cation:\\ from sudden ionization to a finite laser pulse}
\author{T. Joyce}
\affiliation{JILA and Department of Physics, University of Colorado, Boulder, Colorado 80309-0440, USA}
\author{A. Jaron}
\affiliation{Nicolaus Copernicus University in Toru\'{n}, Toru\'{n}, Poland}
\affiliation{SciComp QLab LLC}
\affiliation{JILA and Department of Physics, University of Colorado, Boulder, Colorado 80309-0440, USA}
\affiliation{J. R. Macdonald Laboratory, Department of Physics, Kansas State University, Manhattan, Kansas, USA}
\date{December 29, 2026}

\begin{abstract}
A circularly polarized pulse can ionize benzene so that the hole left behind circulates around the ring. The degenerate electronic states that carry this current are also coupled by the Jahn--Teller effect, so the nuclei cannot be treated as fixed. We describe the current in the cation ground state with quantum nuclei and the three dominant linearly Jahn--Teller-active $e_{2g}$ modes. For sudden ionization into one circulation state, half of the current is lost within 2.5~fs. The electronic pseudoangular momentum passes to nuclear pseudorotation, returns partially (37\%) after 57~fs, and averages 11\% of its fixed-nuclei value. We then treat one-photon ionization by a pulse of finite length, tracing over the photoelectron. When the ionization dipoles vary little over the bandwidth, the result reduces to the sudden-ionization current averaged over the intensity profile of the pulse and multiplied by the polarization of the hole. A 4~fs pulse removes most of the initial reversal of the current but keeps the revival. The hole polarization depends strongly on how the outgoing electron is described. Near threshold, five models disagree in size and even in sign. Above about 2~eV photoelectron energy, the four models that include the molecular field all favor the removal of electrons that rotate against the light, opposite to the Coulomb-wave result. The time dependence of the current is therefore a robust prediction, whereas its initial direction and size are a sensitive test of electron correlation in photoionization.
\end{abstract}
\maketitle

\section{Introduction}

A ring current needs a degenerate pair of electronic states, one for each sense of circulation. In a nonlinear molecule the Jahn--Teller theorem guarantees that this degeneracy is coupled to nuclear motion. Molecules that can carry a persistent ring current are therefore precisely those in which the nuclei cannot be ignored. The question is how fast the coupling changes the current, by how much, and which nuclear motion takes up the electronic angular momentum.

Ring currents induced by a static magnetic field have long served to characterize aromatic molecules~\cite{Gomes2001,Heine2005,Krygowski2014}. A circularly polarized laser pulse can drive much stronger currents, with femtosecond time resolution and without an external magnetic field once the pulse is over~\cite{BarthManz2006,Barth2006,Nobusada2007}. Pump--probe schemes have been proposed to observe them in molecules~\cite{Rodriguez2012,Yuan2017}, and circularly polarized high harmonics from bicircular fields provide short-wavelength pulses of controlled helicity~\cite{Fleischer2014,Kfir2015,Hickstein2015,Huang2018}. Photoionization offers a second route, in which the current is carried by the hole. Helicity-dependent ionization~\cite{Herath2012} and the resulting ring currents~\cite{Eckart2018} have been observed in atoms. We are not aware of a measurement of a photoinduced ring current in a molecule. For benzene, time-dependent density functional calculations with fixed nuclei show that electrons or holes can carry the current, depending on intensity~\cite{Joyce2023}.

In studies of attosecond charge migration, conical intersections are known to cause vibronic dynamics within a few femtoseconds~\cite{Woerner2017}. For ring currents, nuclear motion has been included in several studies of neutral molecules. Kanno \emph{et al.} found that nonadiabatic coupling damps and reverses $\pi$-electron rotation in chiral aromatic molecules~\cite{Kanno2010}, and vibrational effects on ring currents in aromatic rings were treated in Ref.~\cite{Mineo2014}. Nandipati and Vendrell considered the coupling that symmetry requires. For an excited $E$ state of neutral sym-triazine with one effective $e$ mode, Jahn--Teller coupling reduces the largest current by about an order of magnitude, and its direction can depend on photon energy~\cite{Nandipati2020,Nandipati2021}. Currents opposite to the light's helicity can also arise with fixed nuclei~\cite{Nandipati2024}. The cation differs from these cases in two ways. The current is carried by the electronic ground state, and it is prepared by ionization, which leaves the ion entangled with a photoelectron. Nuclear motion is known to limit electronic coherence after photoionization~\cite{Arnold2017}.

Experiments now make the cation a timely case. X-ray absorption has followed Jahn--Teller relaxation in CH$_4^+$ within about 5~fs~\cite{Zinchenko2023} and in the silane cation from the first symmetry breaking to dissociation~\cite{Matselyukh2025}. In the benzene cation, conical intersections between excited states are passed in about 10~fs~\cite{Galbraith2017}, and pseudorotation in excited states has been followed for several hundred femtoseconds by Coulomb-explosion imaging~\cite{Liu2025}. X-ray spectra of the ground-state cation are available~\cite{Epshtein2020}. Attosecond circular dichroism has been proposed as a probe of hole currents in Kr$^+$~\cite{Bai2026}.

Here we follow the ring current in the ground state of the benzene cation in two steps. Section~\ref{sec:sudden} treats sudden ionization into one circulation state, the limit considered in our earlier work~\cite{Joyce2024}, and shows where the angular momentum goes. Section~\ref{sec:pulse} removes both assumptions, suddenness and perfect polarization, by describing one-photon ionization with a pulse of finite length. Section~\ref{sec:main} shows that the two are connected by a simple average over the laser intensity. Sections~\ref{sec:results} and \ref{sec:discussion} give the predicted signals and their limits. To our knowledge, a finite ionizing pulse, the photoelectron, and quantum Jahn--Teller dynamics have not been combined before for a molecular ring current. We use atomic units in equations unless stated otherwise.

\section{Vibronic model}\label{sec:model}

\begin{figure}
\includegraphics[width=\columnwidth]{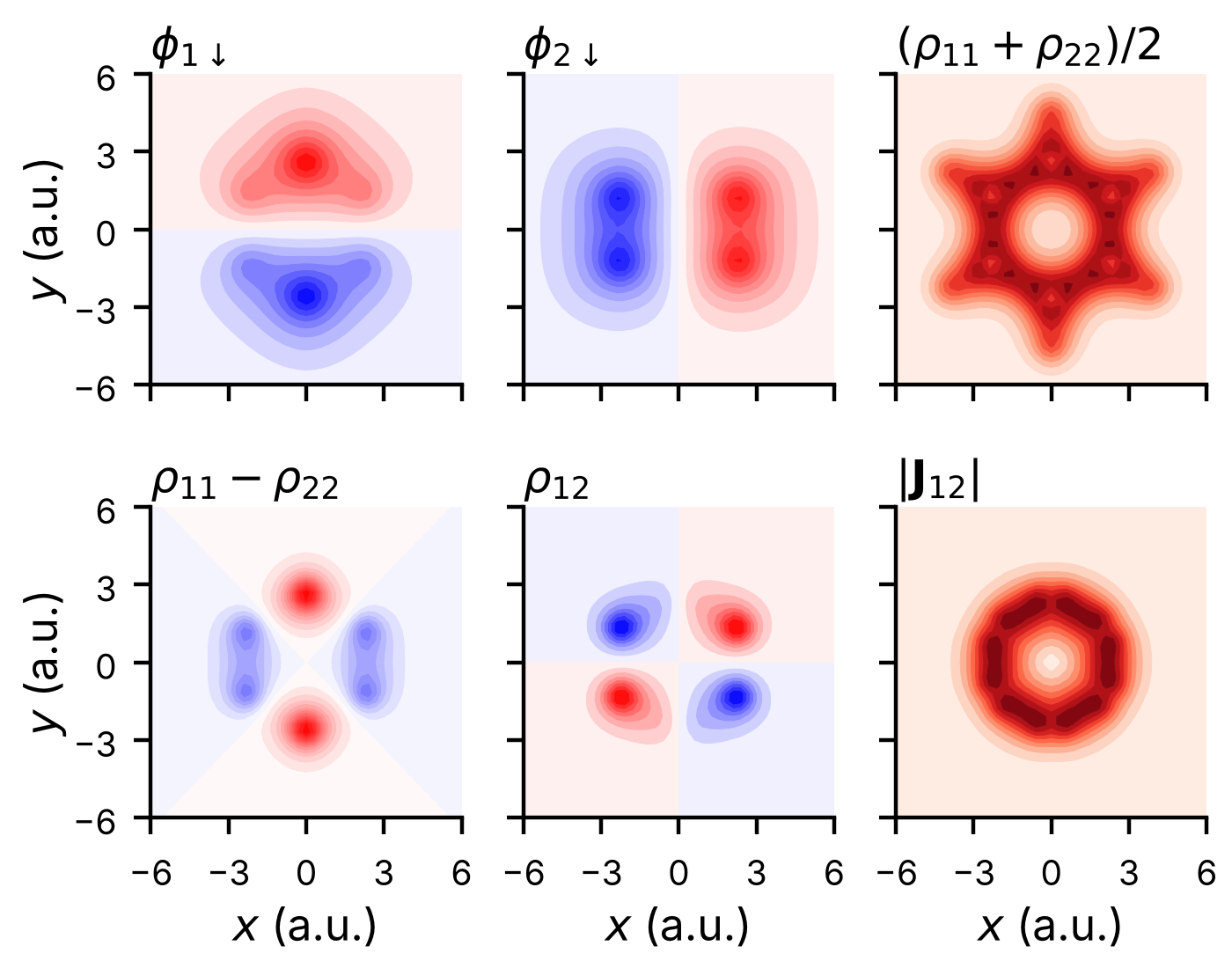}
\caption{Electronic structure of the benzene cation at the $D_{6h}$ geometry from spin-polarized density functional theory, integrated over $z$. Top: the two partially occupied orbitals (integrated over $z>0$) and the mean density of the two degenerate states. Bottom: difference density, cross term $\rho_{12}$, and magnitude of the current density.}
\label{fig:orbitals}
\end{figure}

The ground state of the benzene cation is $\tilde X\,^2E_{1g}$. Let $\Psi_1$ and $\Psi_2$ be its two real, orthogonal components at the $D_{6h}$ geometry. The states
\begin{equation}
\Psi_\pm=\frac{1}{\sqrt2}\left(\Psi_1\mp i\Psi_2\right)
\end{equation}
carry opposite ring currents. We use them as a diabatic basis and define
\begin{equation}
\Lam=|\Psi_+\rangle\langle\Psi_+|-|\Psi_-\rangle\langle\Psi_-| .
\end{equation}
Thus $\ev{\Lam}=\pm1$ for a hole in a pure circulation state, and the current density is
\begin{equation}
\mathbf J(\mathbf r,t)=\ev{\Lam}_t\;\tfrac12\left(\psi_1\nabla\psi_2-\psi_2\nabla\psi_1\right),
\label{eq:J}
\end{equation}
where $\psi_{1,2}$ are the orbitals from which the electron is missing in $\Psi_{1,2}$ (Fig.~\ref{fig:orbitals}; $\psi_1$ is $\phi_{2\downarrow}$ and $\psi_2$ is $\phi_{1\downarrow}$ there). With $\Psi_a=\hat c_a\Psi_{\rm neutral}$, where $\hat c_a$ annihilates an electron in $\psi_a$, the electron is missing from $(\psi_1+i\psi_2)/\sqrt2$ in $\Psi_+$. The sign in $\Psi_\pm$ is reversed because annihilation operators involve complex-conjugated orbital coefficients. Equation~(\ref{eq:J}) then gives the electric current; the net flow of the remaining electrons is opposite, because the electron charge is negative. The magnetic moment and circular dichroism follow the same factor $\ev{\Lam}_t$.

Four $e_{2g}$ modes are Jahn--Teller active at linear order. We keep three and neglect the C--H stretch near 3017~cm$^{-1}$, whose coupling is small~\cite{Applegate2002}. With $n^\pm_\nu=a^\dagger_{\nu\pm}a_{\nu\pm}$ counting quanta that rotate in the two senses,
\begin{align}
\hat H&=\sum_\nu\omega_\nu\left(n^+_\nu+n^-_\nu\right)+\hat V+\hat V^\dagger ,\label{eq:H}\\
\hat V&=|\Psi_-\rangle\langle\Psi_+|\sum_\nu\lambda_\nu\left(a^\dagger_{\nu+}+a_{\nu-}\right),
\end{align}
with $\lambda_\nu=\gamma\,d_\nu\omega_\nu$. The zero of energy is the vertical ionization energy, that is, the zero-point energy is subtracted. The factor $\gamma$ scales the coupling, and $\gamma=1$ is the physical value. The Jahn--Teller energy of a mode is $\tfrac12d_\nu^2\omega_\nu$. In real coordinates the coupling is $\lambda_\nu(q_{\nu x}\sigma_z+q_{\nu y}\sigma_x)$ in the basis $(\Psi_1,\Psi_2)$.

Each transfer $\Psi_+\to\Psi_-$ adds one unit to the pseudorotation $l_\nu=n^+_\nu-n^-_\nu$, so that
\begin{equation}
\hat L=\Lam+\sum_\nu 2l_\nu ,\qquad [\hat H,\hat L]=0 .
\label{eq:L}
\end{equation}
The factor 2 appears because a rotation of the molecule by $\theta$ turns the $e_{2g}$ coordinates by $2\theta$. We call $\hat L$ the vibronic pseudoangular momentum. It labels the symmetry of the states and is not the mechanical angular momentum: the mechanical value is $0.89\hbar$ for an electron in $(\psi_1+i\psi_2)/\sqrt2$, and that of a pseudorotating mode depends on the atomic displacements and is not $2l_\nu\hbar$ in general. In the following, angular momentum means this pseudoangular momentum, given in units of $\hbar$. The part lost from the current reappears as pseudorotation. Equation~(\ref{eq:L}) is exact for linear coupling. Quadratic coupling breaks it, and rotation of the whole molecule, neglected here, would also exchange angular momentum.

\begin{table}
\caption{Mode parameters and resulting sudden-ionization dynamics. Set~A is from the \emph{ab initio} work of Ref.~\cite{Applegate2002}, compares favorably with measured vibronic spectra, and is used throughout. Set~B is a test set with larger couplings, used only to show the sensitivity to the parameters.}
\label{tab:par}
\begin{ruledtabular}
\begin{tabular}{lcc}
 & Set A & Set B\\
\hline
$\omega_{16}$ (cm$^{-1}$), $d_{16}$ & 1571, 0.68 & 1657, 0.80\\
$\omega_{17}$ (cm$^{-1}$), $d_{17}$ & 1152, 0.49 & 1207, 0.51\\
$\omega_{18}$ (cm$^{-1}$), $d_{18}$ & 573, 0.92 & 611, 0.98\\
Jahn--Teller energy (meV) & 92 & 122\\
Lowest vibronic level (eV) & $-0.134$ & $-0.172$\\
Mixing time $\tau$ (fs) & 4.0 & 3.4\\
First zero of $\ev{\Lam}$ (fs) & 4.0 & 3.5\\
First minimum & $-0.15$ & $-0.17$\\
First revival & 0.37 at 57~fs & 0.30 at 54~fs\\
500~fs average & 0.11 & 0.09\\
\end{tabular}
\end{ruledtabular}
\end{table}

\section{Sudden ionization}\label{sec:sudden}

We first consider the limit in which ionization is much faster than the vibronic dynamics. The hole is then created in $\Psi_+$ at $t=0$ with all modes in their ground state, so $\ev{\Lam}=1$. We call this limit sudden ionization. We neglect the difference between the vibrational ground states of the neutral and of the uncoupled cation. A cold sample justifies the vibrational ground state: about 10\% of the molecules have the lowest $e_{2g}$ mode excited at 300~K, but fewer than 0.1\% at 100~K.

\subsection{Why the nuclei must be quantum}

At the symmetric geometry the mean Jahn--Teller force on a hole in a pure circulation state is zero. Classical nuclei that start there at rest never move, and the current would last indefinitely. The decay starts instead from the zero-point spread of the nuclei, which mixes $\Psi_+$ and $\Psi_-$ from the first instant:
\begin{equation}
\ev{\Lam}_t\simeq1-2\left(t/\tau\right)^2,\qquad \tau=\Big(\sum_\nu\lambda_\nu^2\Big)^{-1/2}\approx4.0~\text{fs}.
\label{eq:tau}
\end{equation}
Mean-field (Ehrenfest) dynamics is therefore unsuitable at this conical intersection. Trajectories started from sampled geometries~\cite{Tachikawa2018} contain the initial spread, but not the interference between vibronic levels that produces the revivals described below.

\subsection{Transfer of angular momentum}

\begin{figure}
\includegraphics[width=\columnwidth]{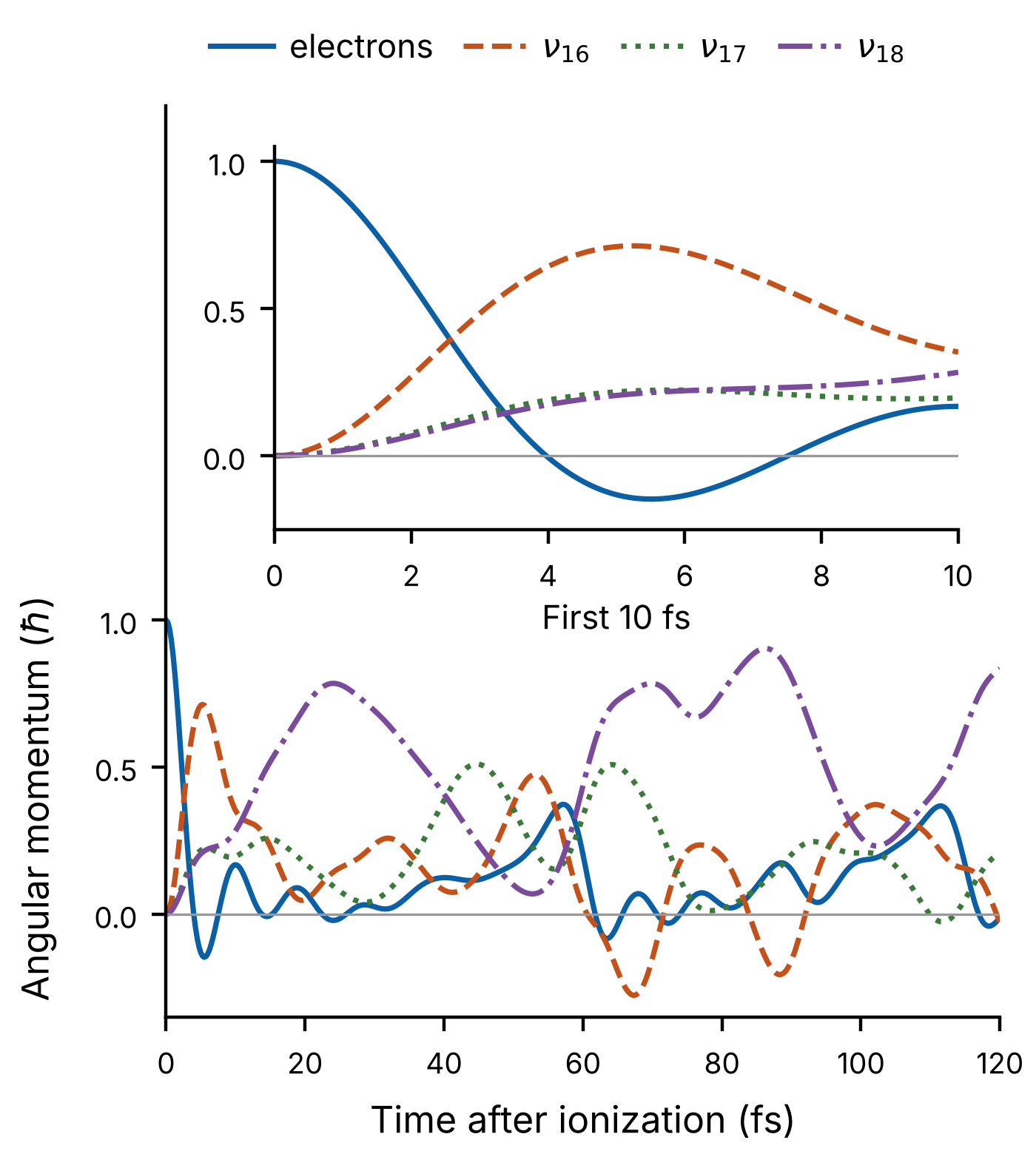}
\caption{Benzene cation C$_6$H$_6^+$ after sudden ionization into the circulation state $\Psi_+$, with the physical Jahn--Teller coupling ($\gamma=1$, set~A of Table~\ref{tab:par}). Pseudoangular momentum of the electrons, $\ev{\Lam}$, which is proportional to the ring current, and of each $e_{2g}$ mode, $\ev{2l_\nu}$. The four curves add up to one at all times. Inset: the first 10~fs. The ring current vanishes at 4.0~fs and is reversed until about 7.5~fs, while $\nu_{16}$ takes up most of the angular momentum.}
\label{fig:transfer}
\end{figure}

Figure~\ref{fig:transfer} shows a cascade. Within a few femtoseconds (inset) the C--C stretch $\nu_{16}$, which has the largest coupling energy $\lambda_\nu$, takes up most of the angular momentum. The current has halved after 2.5~fs, vanishes at 4.0~fs, and reaches $-0.15$ at 5.5~fs, so that it briefly flows backwards. The angular momentum then spreads to $\nu_{17}$ and to the ring deformation $\nu_{18}$, which has the largest dimensionless coupling. Averaged over 500~fs, the electrons hold 11\%, $\nu_{16}$ 19\%, $\nu_{17}$ 18\%, and $\nu_{18}$ 52\%.

The current returns to 0.37 after 57~fs, close to the 58~fs period of $\nu_{18}$, and again near 112~fs. The transfer is thus partly reversible. Heights of revivals beyond about 100~fs are more sensitive to the vibrational basis and to effects outside the model, and we do not rely on them.

\subsection{Dependence on the coupling strength}

\begin{figure*}
\includegraphics[width=\textwidth]{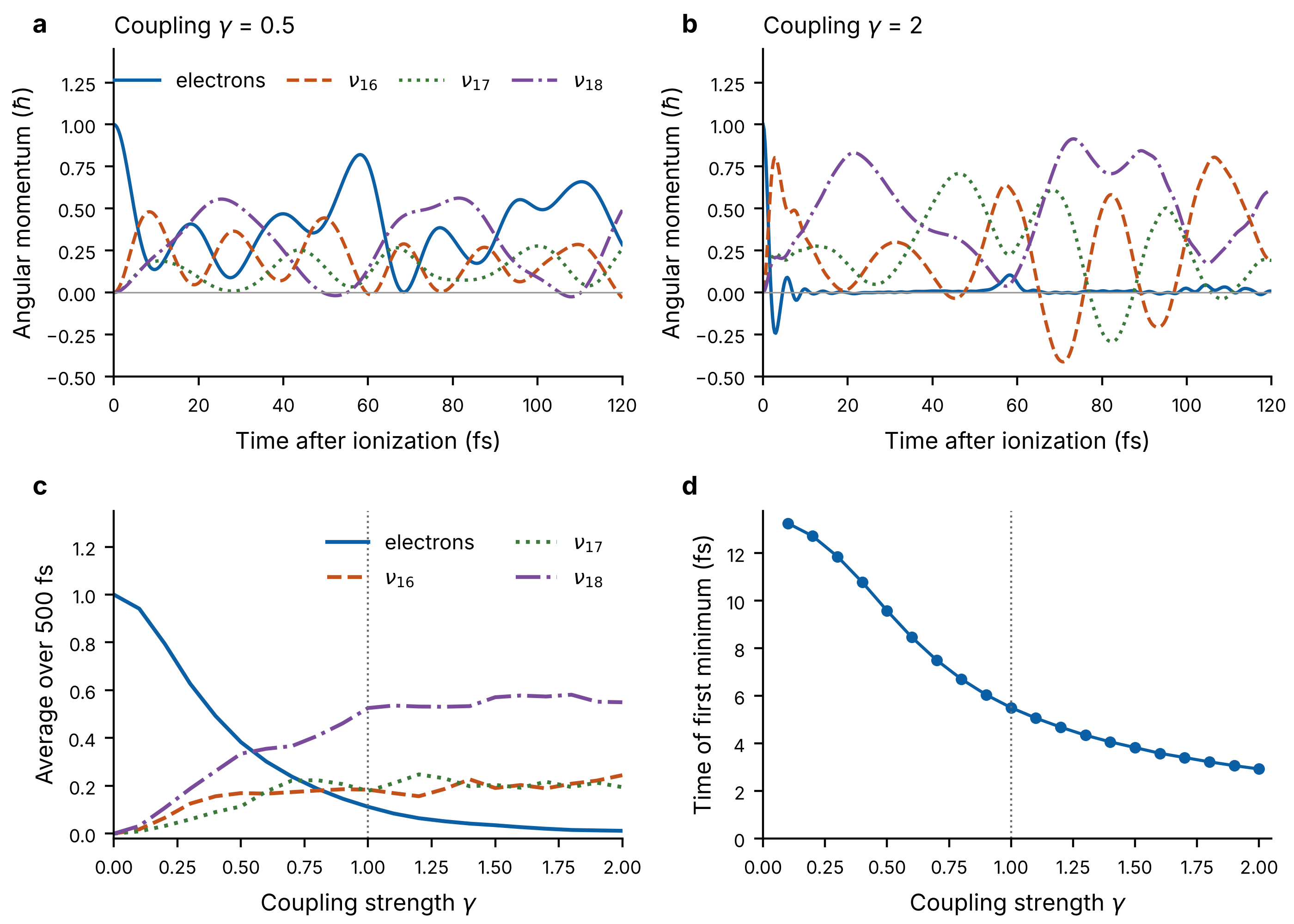}
\caption{Effect of the coupling strength. (a),(b) Pseudoangular momentum of electrons and modes for half and twice the physical coupling. (c) Average angular momentum over 500~fs (Blackman window). (d) Time of the first minimum of $\ev{\Lam}$. Dotted lines mark the benzene cation, $\gamma=1$.}
\label{fig:coupling}
\end{figure*}

Varying $\gamma$ shows how special the benzene cation is (Fig.~\ref{fig:coupling}). Stronger coupling has two effects. First, it speeds up the transfer. The first minimum of the current moves from about 13~fs for weak coupling to 5.5~fs at the physical value and 2.9~fs at twice that value. The current reverses at the first minimum only above about 0.65 of the physical coupling, so the reversal is a sign of strong mixing.

Second, stronger coupling shifts the long-time balance towards the nuclei. The electrons keep on average 38\% of the angular momentum at half the physical coupling, 11\% at the physical value, and 1\% at twice that value. Mode $\nu_{18}$ holds the largest share from about 0.6 of the physical coupling onwards. At twice the physical coupling even the first revival has nearly disappeared [Fig.~\ref{fig:coupling}(b)]. The benzene cation lies between these limits: the current is strongly reduced, but still revives. The reduction by about an order of magnitude is in line with that found for a neutral excited state~\cite{Nandipati2021}.

\section{Ionization by a finite pulse}\label{sec:pulse}

Two assumptions remain: ionization is instantaneous, and the hole starts in a pure circulation state. Neither holds for a real pulse.

\subsection{When does the neutral become a cation?}

There is no single instant. The full state contains the neutral molecule and the cation together with an outgoing electron. Projecting the full state on each cation state gives a time-dependent Dyson amplitude for that electron~\cite{Gritsenko2016,Zhang2026}. Its norm grows during the pulse and gives the ionization probability, and it fixes the state in which the cation is born at each moment. The full state remains pure. The cation alone is in a mixed state, because it is entangled with the photoelectron and because no coherence with the neutral remains once the electron has left~\cite{Selsto2010}. We now evaluate this for weak one-photon ionization.

\subsection{Density matrix of the cation}

The field in the dipole approximation is
\begin{equation}
\bm{\mathcal E}(t)=\mathcal E_0\,e^{-2\ln2\,t^2/T^2}\,\mathrm{Re}\!\left[\eps\,e^{-i(\omega_0t+\phi)}\right],
\label{eq:field}
\end{equation}
where $T$ is the full width at half maximum of the intensity. After the pulse, first-order perturbation theory gives
\begin{align}
|\Psi(t)\rangle&=|0\rangle+\sum_j\!\int\! d^3k\,c_j(\mathbf k)\,e^{-i(E_j+k^2/2)t}\,|\mathbf k\rangle|j\rangle ,\\
c_j(\mathbf k)&=-\tfrac i2\mathcal E_0T\sqrt{\tfrac{\pi}{2\ln2}}\;\eps\!\cdot\!\bm\mu_j(\mathbf k)\,e^{-T^2(E_j+k^2/2-\omega_0)^2/(8\ln2)},
\end{align}
up to the phase $e^{-i\phi}$. The energy of the neutral ground state $|0\rangle$ is set to zero, $|j\rangle$ are the vibronic states of the cation with total energies $E_j$, and $|\mathbf k\rangle$ is a photoelectron scattering state. The carrier-envelope phase drops out of everything that follows.

We expand the cation states in the two diabatic states, $|j\rangle=\sum_a|\Psi_a\rangle|v_{aj}\rangle$ with $a=\pm$, and use the Condon approximation,
\begin{equation}
\bm\mu_j(\mathbf k)=\sum_aF_{aj}\,\bm\mu_a(\mathbf k),\qquad F_{aj}=\langle v_{aj}|v_0\rangle ,
\end{equation}
where $\bm\mu_a$ is evaluated at the symmetric geometry and $v_0$ is the vibrational ground state of the neutral. Tracing over the photoelectron, with kinetic energy $\varepsilon$, gives
\begin{align}
\rho_{jk}(t)&\propto e^{-i(E_j-E_k)t}\,e^{-(E_j-E_k)^2T^2/(16\ln2)}\nonumber\\
&\times\sum_{ab}F_{aj}F_{bk}^*\int_0^\infty\!d\varepsilon\,W_{ab}(\varepsilon)\,e^{-T^2(\varepsilon+\bar E_{jk}-\omega_0)^2/(4\ln2)},
\label{eq:rho}\\
W_{ab}(\varepsilon)&=\sqrt{2\varepsilon}\int d\Omega\,\left[\eps\!\cdot\!\bm\mu_a\right]\left[\eps\!\cdot\!\bm\mu_b\right]^* ,
\end{align}
with $\bar E_{jk}=(E_j+E_k)/2$. Observables follow from the $2\times2$ electronic density matrix $\rho^{\rm el}_{ab}=\sum_{jk}\langle v_{bk}|v_{aj}\rangle\rho_{jk}$. Any pulse length, polarization, and photon energy enters only through Eq.~(\ref{eq:rho}).

\subsection{Symmetry and hole polarization}

Let the light propagate along the molecular axis with positive helicity. It can remove the electron that rotates with the field or the one that rotates against it. We call the corresponding strengths, integrated over all directions of the photoelectron, $S_{\rm c}(\varepsilon)$ and $S_{\rm a}(\varepsilon)$, and we let $\Psi_+$ denote the state left by the first process. By symmetry there is no coherence between $\Psi_+$ and $\Psi_-$. The hole is therefore born with polarization
\begin{equation}
P_0(\varepsilon)=\frac{S_{\rm c}(\varepsilon)-S_{\rm a}(\varepsilon)}{S_{\rm c}(\varepsilon)+S_{\rm a}(\varepsilon)} ,\qquad |P_0|\le1 .
\label{eq:P0}
\end{equation}
Appendix~\ref{app:sym} relates $S_{\rm c}$ and $S_{\rm a}$ to the dipole tensor. For ellipticity $\epsilon$ the numerator is multiplied by $2\epsilon/(1+\epsilon^2)$.

Linearly polarized light in the molecular plane creates no net current. It creates instead a coherence between $\Psi_+$ and $\Psi_-$, that is, an unequal population of $\Psi_1$ and $\Psi_2$. The initial anisotropy is $S_{\rm a}/(S_{\rm c}+S_{\rm a})=(1-P_0)/2$, up to a contribution of partial waves with $l\ge7$ that is negligible here, and it gives an oscillating charge density and electric quadrupole moment. For light polarized along $x$,
\begin{equation}
\rho_{\rm ion}(\mathbf r,t)=\frac{\rho_{11}+\rho_{22}}{2}+\chi(t)\,\frac{\rho_{11}-\rho_{22}}{2},
\end{equation}
with $\chi=\rho^{\rm el}_{11}-\rho^{\rm el}_{22}$.

\section{A pulse averages the sudden result}\label{sec:main}

The factor $e^{-(E_j-E_k)^2T^2/(16\ln2)}$ in Eq.~(\ref{eq:rho}) suppresses coherence between vibronic levels that are far apart in energy. It is the Fourier transform of the normalized intensity profile,
\begin{equation}
g(t)=\frac{2}{T}\sqrt{\frac{\ln2}{\pi}}\;e^{-4\ln2\,t^2/T^2} .
\end{equation}
If the dipole functions vary little over the bandwidth and the pulse is not cut off by the ionization threshold, the energy integral in Eq.~(\ref{eq:rho}) is the same for all pairs of levels. The current after the pulse is then
\begin{equation}
\boxed{\;\ev{\Lam}_t=P_0\int_{-\infty}^{\infty}dt'\,g(t')\,\Lambda_{\rm sud}(t-t')\;}
\label{eq:main}
\end{equation}
where $\Lambda_{\rm sud}$ is the sudden-ionization current of Sec.~\ref{sec:sudden}, taken as zero before ionization. The same relation holds for the charge signal, with its own sudden curve and initial anisotropy.

The current after the pulse is thus a superposition of copies of $\Lambda_{\rm sud}(t)$ with shifted starting times, weighted by the intensity profile. The vibronic dynamics itself is unchanged. Equation~(\ref{eq:main}) gives the signal for every pulse length from a single propagation, and it reduces to Sec.~\ref{sec:sudden} for $T\to0$ and $P_0=1$.

Two conditions limit it. It applies after the pulse, and we use it for $t\ge1.5\,T$. It also requires the photoelectron energy to exceed the bandwidth. Comparison with the full expression, Eq.~(\ref{eq:rho}), for flat dipoles and 10.1~eV photons shows deviations of about 0.01 for a 4~fs pulse and 0.04 for a 2~fs pulse. All results with dipoles below use the full expression.

This representation admits an effective interpretation as an incoherent average over ionization times under the stated approximations. Its use here is to connect the sudden and finite-pulse descriptions and to show which part of the vibronic dynamics can survive.

\section{Results for finite pulses}\label{sec:results}

\subsection{Effect of pulse length}

\begin{figure*}
\includegraphics[width=\textwidth]{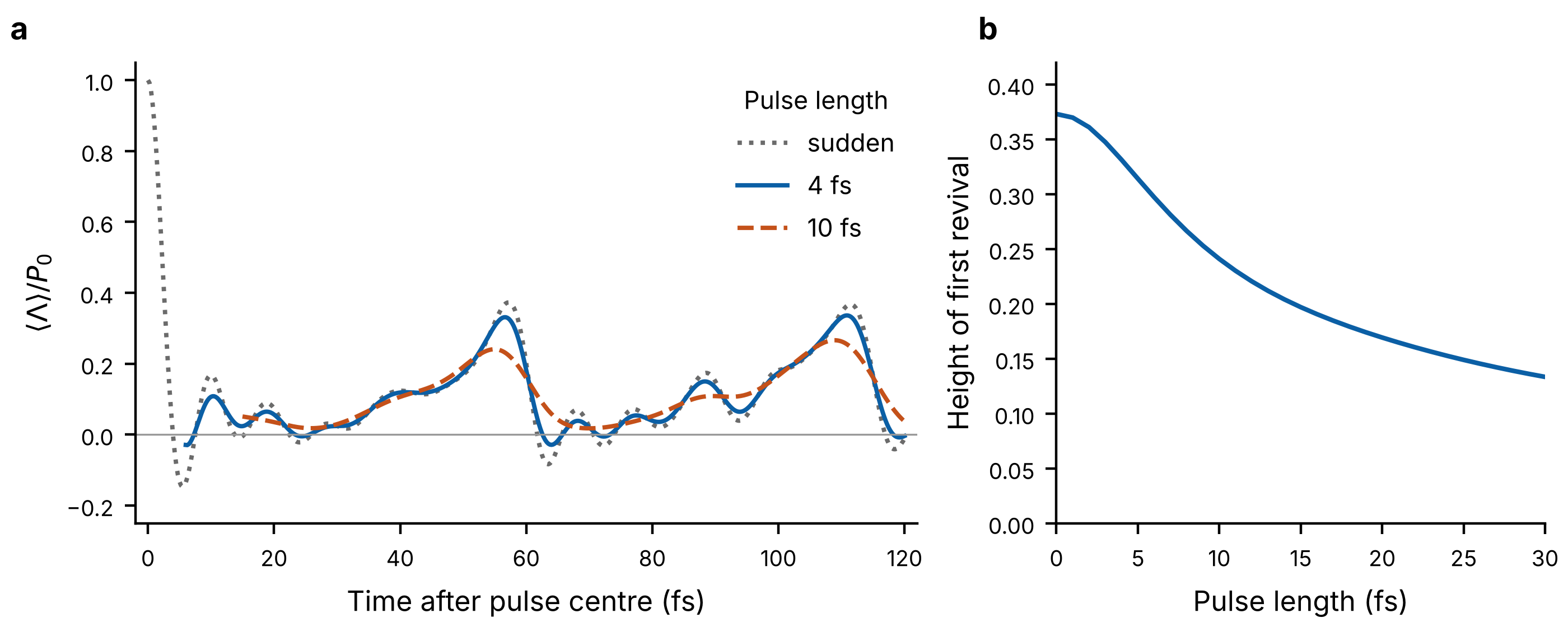}
\caption{Effect of the pulse length (intensity full width at half maximum). (a) Current relative to the initial hole polarization. Finite-pulse curves start at $1.5\,T$. (b) Height of the first revival.}
\label{fig:pulse}
\end{figure*}

\begin{table}
\caption{Surviving fraction of the oscillation at each mode frequency, $\exp[-\omega_\nu^2T^2/(16\ln2)]$, and height of the first revival of $\ev{\Lam}/P_0$ (set~A).}
\label{tab:filter}
\begin{ruledtabular}
\begin{tabular}{lcccc}
Pulse length & $\nu_{16}$ & $\nu_{17}$ & $\nu_{18}$ & Revival\\
\hline
sudden & 1 & 1 & 1 & 0.37\\
4 fs & 0.88 & 0.93 & 0.98 & 0.33\\
10 fs & 0.45 & 0.65 & 0.90 & 0.24\\
20 fs & 0.04 & 0.18 & 0.66 & 0.17\\
\end{tabular}
\end{ruledtabular}
\end{table}

A finite pulse blurs fast oscillations more than slow ones (Table~\ref{tab:filter}, Fig.~\ref{fig:pulse}). The brief reversal of the current is driven mainly by $\nu_{16}$ and is nearly lost: after a 4~fs pulse the minimum is $-0.03$ instead of $-0.15$. The revival is governed by the slower $\nu_{18}$ and falls only from 0.37 to 0.33, and to 0.24 for a 10~fs pulse. The long-time average, 0.11, does not depend on the pulse length. Seeing the initial loss of current requires a pulse clearly shorter than the mixing time of 4~fs. Seeing the revival does not.

\subsection{Hole polarization and signals}

\begin{figure*}
\includegraphics[width=\textwidth]{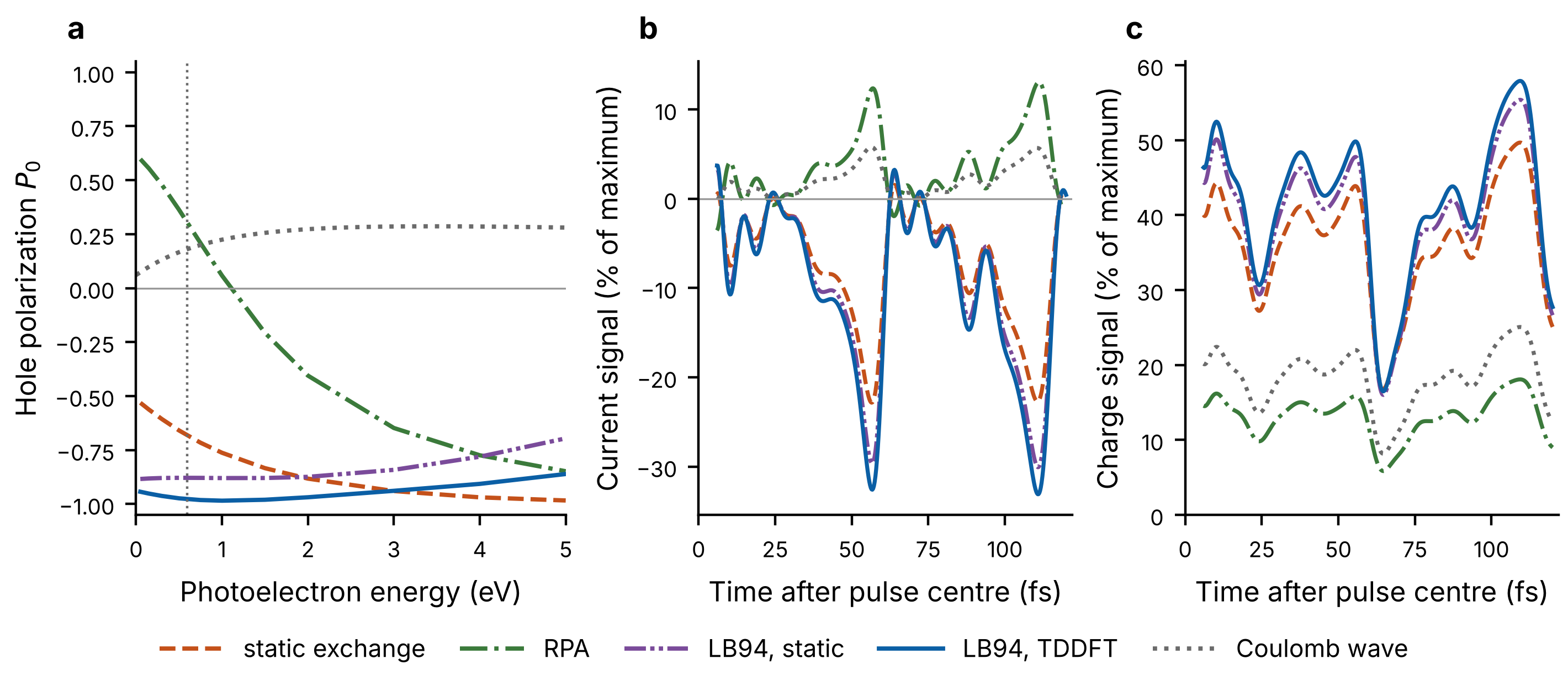}
\caption{Hole polarization and signals for five descriptions of the outgoing electron. (a) Polarization of the hole for circular light along the molecular axis. Positive values mean that electrons rotating with the light are removed preferentially. The dotted line marks the photoelectron energy for a 10.1~eV photon and the lowest cation level. (b) Current signal $\ev{\Lam}$ after a circular pulse and (c) charge signal $\chi$ after a linear pulse in the molecular plane, both 4~fs long at 10.1~eV. For the current, 100\% means that every hole is in $\Psi_+$. For the charge, it means that every hole is in $\Psi_1$.}
\label{fig:signals}
\end{figure*}

Populating mainly the cation ground state requires a photon energy just above threshold. We use 10.1~eV. For $T=4$~fs the bandwidth is 0.46~eV. Measured absorption and ionization data for this region are given in Ref.~\cite{Rennie1998}.

The polarization $P_0$ depends on the wave function of the outgoing electron, so we compare five descriptions (Appendix~\ref{app:num}): Coulomb waves, which replace the ion by a point charge; the static-exchange field of the ion; the random-phase approximation (RPA), which adds screening and the coupling between the two hole states; and the LB94 potential~\cite{LB94}, without and with time-dependent response (TDDFT). The results disagree strongly [Fig.~\ref{fig:signals}(a)]. At 0.5~eV photoelectron energy $P_0$ is $+0.17$ with Coulomb waves, $+0.36$ in RPA, and $-0.66$, $-0.88$, and $-0.97$ in static exchange, static LB94, and TDDFT.

The reason lies in one channel. Removal of an electron that rotates with the light leads to continuum waves with the symmetry of the empty $\pi^*$ orbital ($e_{2u}$). In the molecular field this orbital is bound and takes much of the strength of that symmetry away from the continuum. A point charge has no such orbital, and Coulomb waves overestimate this channel. Near threshold the remaining strength depends on the position of the strong $\pi\to\pi^*$ band, which is observed at 178~nm (6.97~eV)~\cite{Pantos1978}, about 2.3~eV below threshold. Our RPA places it about 1~eV and our TDDFT about 3~eV below threshold. Neither therefore settles the sign of $P_0$ at 10.1~eV. From 2 to 5~eV all four models with the molecular field give a negative $P_0$. In this range light preferentially removes the electron that rotates against it, opposite to the prediction of Coulomb waves.

The signals inherit this uncertainty [Fig.~\ref{fig:signals}(b),(c)]. After a 4~fs pulse at 10.1~eV the largest current signal within 100~fs is $-23\%$ in static exchange, $-30\%$ and $-33\%$ with LB94, $+12\%$ in RPA, and $+6\%$ with Coulomb waves. In all cases it occurs near the revival at 57~fs. The shape of the curves is nearly the same, as Eq.~(\ref{eq:main}) requires. The charge signal is larger than the current signal in every model. Its maximum is 1.3 to 1.9 times that of the current in the four models with the molecular field. For other polarizations of light propagating along the axis, the current signal scales as $2\epsilon/(1+\epsilon^2)$ and the charge signal as $(1-\epsilon^2)/(1+\epsilon^2)$.

\subsection{Sensitivity to the parameters}

Set~B, with a 30\% larger Jahn--Teller energy, gives the same picture (Table~\ref{tab:par}). For a 4~fs pulse the revival is 0.26 instead of 0.33, and the largest current signal in static exchange is $-18\%$ instead of $-23\%$. The conclusions do not depend on the choice of set, but the numbers do.

\begin{figure}[t]
\includegraphics[width=0.95\columnwidth]{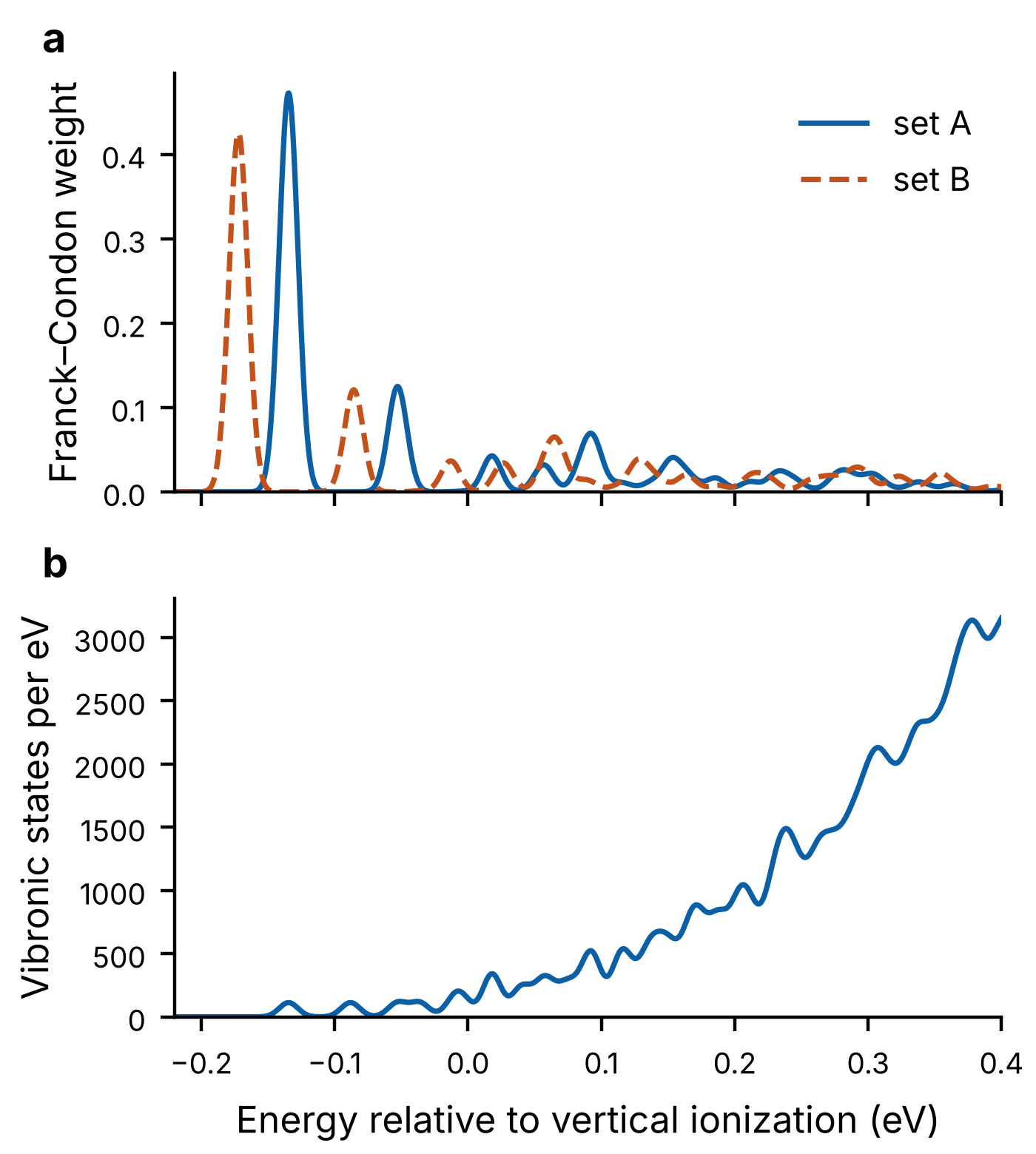}
\caption{Vibronic levels of the benzene cation. (a) Franck--Condon weights for the two parameter sets. The lowest level has weight 0.47 (set~A) and 0.43 (set~B). (b) Density of vibronic states for set~A. Levels are broadened by $\exp[-(E-E_j)^2/W^2]$ with $W=0.01$~eV.}
\label{fig:fc}
\end{figure}

\section{Discussion and outlook}\label{sec:discussion}

\emph{Measurement.} The current is the part of the signal that changes sign with the helicity of the pump. Its sign relative to the helicity is the sign of $P_0$. Measuring it, even without an absolute scale, would discriminate between the descriptions in Fig.~\ref{fig:signals}. A revival near 57~fs would identify $\nu_{18}$ and the vibronic origin of the signal. It does not depend on the sign of $P_0$. The charge dynamics after a linearly polarized pulse is the larger signal and a useful first step. The numbers above assume molecules aligned with their plane perpendicular to the beam, and random orientation reduces the current signal.

\emph{Control.} The photon energy changes $P_0$. In RPA the sign of the largest current signal reverses between 10.5 and 11~eV, whereas the other models show no reversal. Faster photoelectrons are described more consistently, but the pulse then also reaches excited cation states, which a two-state model does not contain.

\emph{Limits of the model.} We neglect quadratic Jahn--Teller coupling, the C--H stretch, excited cation states, temperature, molecular rotation, and the action of the laser on the cation. A multistate Hamiltonian for the benzene cation exists~\cite{Hannibal2024} and would allow excited states to be added. The Condon approximation assumes that the ionization dipoles do not depend on geometry, which is reasonable for the narrow range of geometries covered by the vibrational ground state of the neutral. The electronic operators are likewise taken at the symmetric geometry. The current of Eq.~(\ref{eq:J}) is divergence-free, whereas the charge density oscillates on vibrational time scales, so the continuity equation holds only approximately. The missing part of the current is of the order of the slow change in charge. The largest uncertainty is $P_0$ near threshold. Our models include ionization from the highest occupied orbitals only. A calculation that couples all occupied orbitals and reproduces the $\pi\to\pi^*$ band is needed to fix its sign.

\emph{Resonant ionization.} In our earlier calculations the pulse ionized benzene through a resonant excited state~\cite{Joyce2023}. That intermediate state is itself degenerate and Jahn--Teller active. The nuclei then move before the cation is born, and Eq.~(\ref{eq:main}) no longer applies. This case needs the time-dependent Dyson amplitude as a source for the cation, with vibronic coupling in both the neutral and the cation. It would connect the present work with the neutral excited states of Refs.~\cite{Nandipati2020,Nandipati2021}.

\emph{Other systems.} The method needs a degenerate electronic state, its linear couplings, and its ionization dipoles. It can be applied to other molecules with a threefold or higher axis. Exchange of angular momentum between electrons and vibrations is also studied in solids in terms of chiral phonons~\cite{Juraschek2025}. An isolated molecule is a case in which both partners can be treated quantum mechanically, although our numbers do not transfer to solids.

\section{Conclusion}

Jahn--Teller coupling removes half of a hole ring current in the benzene cation within 2.5~fs and reduces its long-time average to about one tenth. The pseudoangular momentum is not lost but moves to nuclear pseudorotation, mainly of the lowest $e_{2g}$ mode, and partly returns after 57~fs. In the slowly varying continuum approximation, a finite ionizing pulse preserves the underlying vibronic dynamics while averaging the current over the pulse intensity profile. This hides the first femtoseconds but preserves the revival. The initial direction and size of the current are set by how ionization selects one circulation direction. This selection depends on electron correlation, so that a measurement of the current's direction would test the theory of photoionization near threshold.

\begin{acknowledgments}
This research was funded by the Polish National Agency for Academic Exchange (NAWA) under the Polish Returns (Polskie Powroty) programme. A.~J. gratefully acknowledges support for a postdoctoral position at the J.~R. Macdonald Laboratory, Department of Physics, Kansas State University, Manhattan, Kansas, and support from the National Science Foundation, awards PHY-2317149 and PHY-2110628. Funding during the final months of the project was provided by the Chemical Sciences, Geosciences, and Biosciences Division, Office of Basic Energy Sciences, Office of Science, U.S. Department of Energy, Grant No.~DE-FG02-86ER13491. The AI tool Claude (Anthropic) assisted in revising the manuscript.
\end{acknowledgments}

\appendix

\section{Symmetry of the dipole functions}\label{app:sym}

In the real basis $\Psi_{1,2}$ define
\begin{equation}
M_{ab\alpha\beta}(\varepsilon)=\sqrt{2\varepsilon}\int d\Omega\;\mu^*_{a\alpha}\,\mu_{b\beta},\qquad \alpha,\beta\in\{x,y,z\}.
\end{equation}
Here $\bm\mu_a$ refers to the orbital $\psi_a$ from which the electron is removed. We take $z$ along the sixfold axis, $\psi_1$ odd and $\psi_2$ even under $x\to-x$. With the pairs $(a,\alpha)$ as a single index, $M$ is a $6\times6$ matrix that commutes with the generators of $D_{6h}$. The rotation by $60^\circ$ is the product
\begin{equation}
R_z=\begin{pmatrix}c&-s\\ s&c\end{pmatrix}\otimes\begin{pmatrix}c&-s&0\\ s&c&0\\ 0&0&1\end{pmatrix},\quad c=\tfrac12,\ s=\tfrac{\sqrt3}{2},
\end{equation}
where the first factor acts on the electronic states and the second on the Cartesian components. The reflections are diagonal. Of the 36 elements, ten can be nonzero and obey
\begin{align}
M_{11xx}&=M_{22yy}, & M_{11yy}&=M_{22xx}, & M_{11zz}&=M_{22zz},\nonumber\\
M_{12xy}&=M_{21yx}, & M_{12yx}&=M_{21xy}, &&\nonumber\\
\multispan6{$M_{12xy}+M_{12yx}=M_{11xx}-M_{11yy}.$\hfil}
\end{align}
The strengths of Eq.~(\ref{eq:P0}) are $S_{\rm c}+S_{\rm a}=M_{11xx}+M_{11yy}$ and $S_{\rm c}-S_{\rm a}=M_{12yx}-M_{12xy}$. The initial charge anisotropy for light polarized along $x$ is $(M_{11xx}-M_{11yy})/(M_{11xx}+M_{11yy})$.

\section{Numerical details}\label{app:num}

\emph{Vibronic dynamics.} The Hamiltonian~(\ref{eq:H}) is represented in harmonic-oscillator states with up to 13 quanta in total, and up to 15 for the strongest coupling in Fig.~\ref{fig:coupling}. There, reducing the limit by two changes the 500~fs average by less than 0.002. Time evolution and Eq.~(\ref{eq:rho}) are evaluated in a Krylov space of up to 260 vectors built on the initial state. Changing the limit from 11 to 13 quanta changes $\ev{\Lam}$ by at most 0.001 during the first 100~fs. The conservation law~(\ref{eq:L}) holds to machine precision. The levels are shown in Fig.~\ref{fig:fc}. The lowest one is twofold degenerate and carries almost half of the weight. The first excited level lies 46~meV above it, below the lowest vibrational quantum of 71~meV, as expected for linear coupling. The density of states grows rapidly, with more than 500 states below 0.41~eV, but most of them carry little weight.

\emph{Electronic structure.} The neutral and the cation are computed with the Octopus code~\cite{Marques2003,Castro2006,Andrade2015} and the B3LYP functional~\cite{Stephens1994} at $|{\rm CC}|=1.39$~\AA\ and $|{\rm CH}|=1.09$~\AA, with a grid spacing of 0.3~a.u., a spherical box of radius 10~a.u., and Troullier--Martins pseudopotentials~\cite{Troullier1991}. In the cation the two degenerate spin-down orbitals are each half occupied, which keeps the density fully symmetric. The vertical ionization energy is 9.64~eV. With the lowest level of set~A this gives an adiabatic value of 9.51~eV, compared with the measured 9.24~eV.

\emph{Dipoles.} The strengths are $S(\varepsilon)=\langle d|\delta(\varepsilon-\hat h)|d\rangle$, where $|d\rangle$ is the ionized orbital multiplied by the dipole operator and $\hat h$ the Hamiltonian of the outgoing electron, with $\varepsilon$ its kinetic energy. The Coulomb-wave curve uses the orbitals of the calculation above and regular Coulomb waves with $l\le20$.

For the other models we solve $(\hat h-\varepsilon)|x\rangle=|d\rangle$ with outgoing Coulomb waves at a radius of 40~a.u. Then $S=\mathrm{Im}\langle d|x\rangle/\pi$, and in the coupled models the outgoing flux gives the strength of each hole state. The solution is expanded in partial waves with $l\le20$ around the ring center and in finite elements along the radius. The bound orbitals are computed at the same geometry with PySCF~\cite{PySCF2020} in the aug-cc-pVTZ (C) and cc-pVTZ (H) basis sets. The models are as follows. (i)~Static exchange: the Hartree--Fock field of the ion with frozen orbitals and the hole spread evenly over the pair, including nonlocal exchange. (ii)~RPA: time-dependent Hartree--Fock response of the highest occupied pair, with both hole states coupled. (iii)~LB94: the local potential of Ref.~\cite{LB94} for the neutral. (iv)~TDDFT: LB94 with the response of the highest occupied pair and the adiabatic local-density kernel. LB94 has been used before for the photoionization of benzene~\cite{Stener2001}.

The method reproduces the exact hydrogen 1s cross section to $10^{-4}$. For Coulomb waves it reproduces the original curve of $P_0$ to 0.01 between 1 and 5~eV. Near threshold the original curve is lower (0.09 instead of 0.14 at 0.1~eV), which is consistent with an orbital confined to the 10~a.u. box. The lowest $e_{2u}$ level in static exchange approaches the Gaussian-basis value of $-2.69$~eV with increasing $l_{\max}$ ($-2.53$~eV for 20 and $-2.64$~eV for 28). Raising $l_{\max}$ from 20 to 28 in the coupled Hartree--Fock model without ground-state correlation changes $P_0$ by at most 0.07.

\end{document}